\documentclass[lettersize,journal]{IEEEtran}
\usepackage{amsmath,amsfonts}
\usepackage{algorithmic}
\usepackage{algorithm}
\usepackage{tabularx} 
\usepackage{array}
\usepackage{multirow}
\usepackage[caption=false,font=normalsize,labelfont=sf,textfont=sf]{subfig}
\usepackage{textcomp}
\usepackage{stfloats}
\usepackage{url}
\usepackage{verbatim}
\usepackage{graphicx}
\usepackage{cite}
\usepackage{adjustbox}
\usepackage{xcolor}
\usepackage{soul}
\usepackage{makecell}

\begin{document}

\title{Noninvasive Technique for Real-Time Estimation of Bulk Relative Permittivity and Effective Conductivity using Microwave-Frequency Transmission Measurements}

\author{Tessa A. Haldes,~\IEEEmembership{Graduate Student Member,~IEEE}, Hai-Han Sun,~\IEEEmembership{Senior Member,~IEEE}, \\ and Susan C. Hagness,~\IEEEmembership{Fellow,~IEEE}
\thanks{This work was supported by the Thelma Estrin Department Chair and the Philip D. Reed Chair in Electrical and Computer Engineering at the University of Wisconsin-Madison, and the IEEE Antennas and Propagation Society Doctoral Research Grant. }
\thanks{The authors are with the Department of Electrical and Computer Engineering, University of Wisconsin–Madison, Madison, WI 53706 USA (e-mail: haldes@wisc.edu and tessahaldes@gmail.com; haihan.sun@wisc.edu; susan.hagness@case.edu)}
}


\maketitle

\begin{abstract}
Fast, non-invasive measurement of bulk microwave-frequency dielectric properties is essential for many microwave sensing, imaging, and therapeutic applications. Existing non-contact transmission-measurement-based methods provide estimates of relative permittivity but not effective conductivity. We address this gap by presenting and experimentally validating a transmission measurement based technique that concurrently estimates both relative permittivity and effective conductivity. The method uses a pair of antennas to acquire swept-frequency transmission data, from which synthesized time-domain pulses are generated. The pulse delay and amplitude ratio between calibration and test measurements are used to derive the attenuation constant and phase constant of the medium under test, from which the complex permittivity is obtained. The technique is evaluated using measurements on homogeneous binary mixtures of water and methanol spanning a wide range of mixture percentages and temperatures, with open-ended dielectric probe measurements providing ground-truth data. Using a water calibration method, we obtained a mean estimation error in estimated relative permittivity below 5\% and a mean estimation error in the imaginary part of the complex permittivity below 1\% of the magnitude of the reference complex permittivity. The low-level error is well within the reported uncertainty of open-ended coaxial probe measurements. This simple, fast, and efficient bulk dielectric properties estimation technique has strong potential for applications that require near-real-time material characterization.
\end{abstract}

\begin{IEEEkeywords}
Complex permittivity, dielectric properties, transmission coefficient, transmission measurement
\end{IEEEkeywords}

\section{Introduction}

\IEEEPARstart{T}{echniques} for estimating the internal spatially averaged (i.e. bulk) microwave-frequency dielectric properties of objects from non-invasive measurements are of interest for a host of applications. For spatially heterogeneous objects, these bulk properties can provide insight into the relative composition of the underlying constituents, such as breast tissue density assessment \cite{mojabi_assessment_2025}. For spatially homogeneous media, the bulk properties can provide an indication of temperature or mixture composition \cite{ellison_permittivity_2007, haldes_temperature-_2025, kaatze_complex_1989, buckley_circular_1958}. Bulk dielectric properties estimates also have utility for designing array-based signal transmissions to achieve an internal focus via beamforming for hyperthermia treatment (e.g. \cite{zastrow20103d}) or calibrating algorithms for post-processing of array-based signal measurements, such as diagnostic radar imaging which relies on a propagation model and thus requires an estimate of the bulk properties of the object (e.g., \cite{bond_2003}). In these scenarios, there is no direct access to the interior of the media for direct dielectric properties measurements using an open-ended coaxial probe technique, but the medium under test may be surrounded by, at a minimum, a pair of antennas for non-contact transmission or reflection measurements. 


Reflection measurement techniques \cite{mazumder_free-space_2023, luo_measurement_2025, chan_material_2015, zhang_single-frequency_2021} have been explored for estimating either the dielectric constant only or in some cases the complex permittivity, but these methods rely on the use of a metal reflector on the opposite side of the object. Transmission measurement techniques have been explored for estimating the dielectric constant \cite{bourqui_system_2016, mojabi_fast_2025, wang_dielectric_2024, janani_hepatic_2021, norouzzadeh_numerical_2020, zamani_estimation_2017, haldes_estimating_2024}  and more recently extended to estimate the attenuation level as well \cite{mojabi_aps_ursi}, but not the underlying effective conductivity.  

We propose a transmission-measurement-based technique for estimating both the bulk relative permittivity and effective conductivity concurrently. Estimating effective conductivity is an important advance in transmission measurement based dielectric estimation techniques and increases the utility of this class of methods. The proposed technique is non-invasive and does not require contact between the antennas and the testing volume. We evaluate the performance of this technique using a versatile experimental testbed comprising of a binary mixture of water and methanol for which both the mixture percentage and the temperature is varied to create a large number of test scenarios. Estimation results in this study compare favorably against ground-truth data obtained via coaxial probe measurements. 

\section{Dielectric Properties Estimation Technique}
\begin{figure}[t]
\centering
\includegraphics[width=.9\columnwidth]{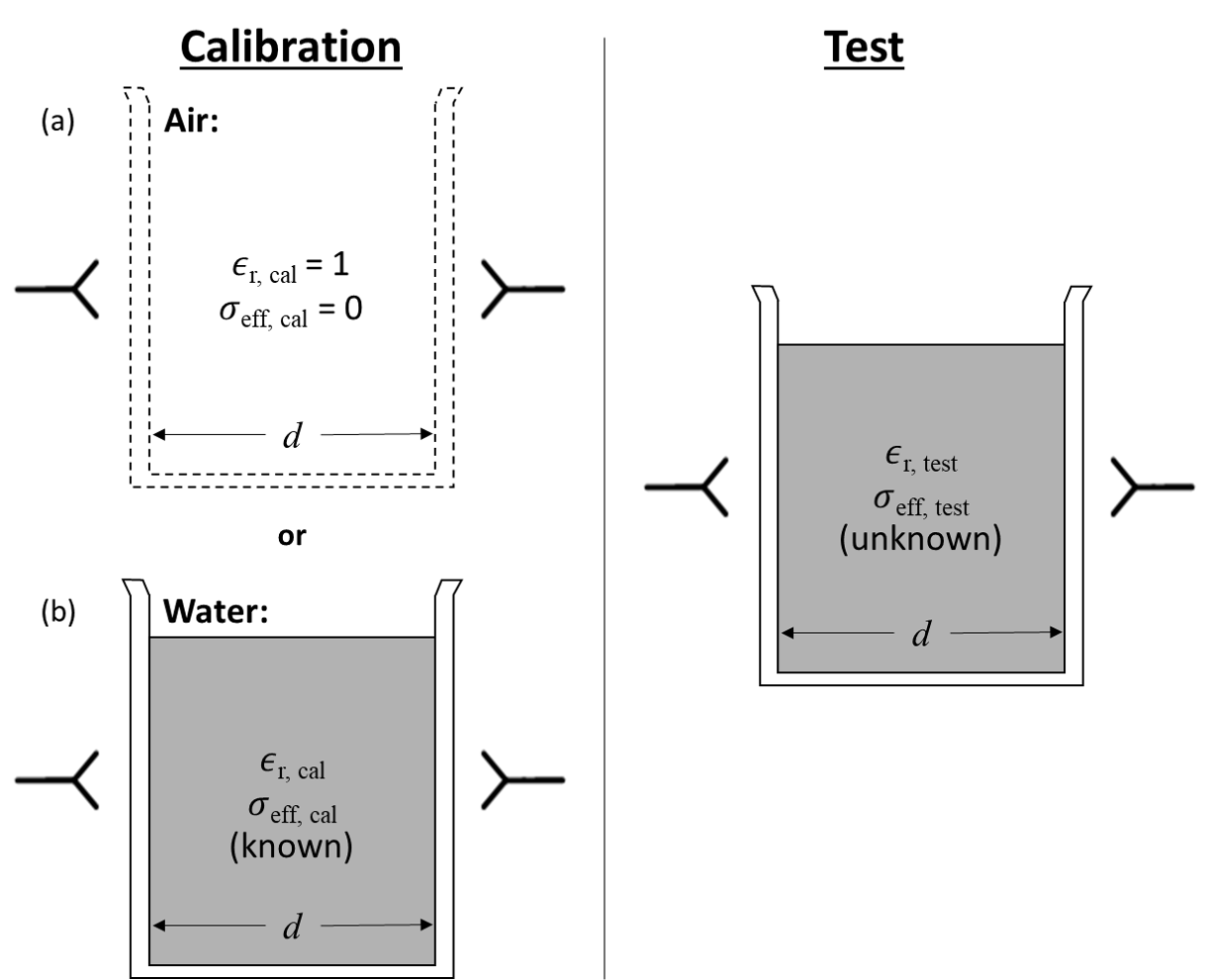} \\
\caption{Calibration and test transmission measurement setups. Antenna positioning does not change between measurements. The calibration measurements are performed with a known dielectric, either air (no beaker) or water (in a beaker) between the antennas. The test measurement is performed with an unknown dielectric (in a beaker) between the antennas.}
\label{fig_eq_cal}
\end{figure}

The transmission measurement configuration consists of two compact wideband antennas placed on opposite sides of the transmission medium. We perform swept-frequency $S_{21}$ measurements over a wide frequency range to enable the synthesis of time-domain (pulse) measurements. The time-domain signals are obtained by scaling the $S_{21}$ data by the amplitude and phase spectrum of the desired pulse waveform and performing an inverse discrete Fourier transform. We process the data in the time domain to avoid the complications of phase wrapping in the frequency domain. We determine the dielectric properties of the material under test by analyzing the pulse delay ($\Delta t$) and amplitude ratio ($A$) between two measurements: transmission through a calibration medium and transmission through the material under test.

The calibration measurement and test measurement setups are shown in Fig. \ref{fig_eq_cal}. Here, we illustrate the technique for a material under test that is inside a glass beaker, but this technique is not limited to beaker-based measurements. The calibration measurement determines the transmission coefficient when there is a material with known dielectric properties, namely air (free space) or water, between the two antennas, as shown in the top and bottom schematics, respectively, on the left side of Fig. \ref{fig_eq_cal}. When using air as the calibration medium, the measurement is performed without the beaker present. When using water as the calibration medium, the measurement is performed with a water-filled beaker between the antennas. The test measurement determines the transmission coefficient when there is a material with an unknown complex permittivity inside the beaker, as shown on the right side of Fig. \ref{fig_eq_cal}. Although the medium changes, the configuration remains the same (i.e., same antennas in the same position). 

The pulse delay between the test and calibration measurements is determined from the difference in the times of arrival of the two synthesized transmitted pulses using the peak amplitude of the envelope of each signal. We define $f_1(t)$ as the envelope of the test signal and $f_0(t)$ as the envelope of the calibration signal. We determine time $t_1$ such that ${f_1(t_1)=\max(f_1(t))}$ and time $t_0$ such that ${f_0(t_0)=\max(f_0(t))}$. The time delay is then defined as $\Delta t = t_1 - t_0$. The amplitude ratio, $A$, is defined as the ratio of the maximum amplitude of the test signal's envelope to the maximum amplitude of the calibration signal's envelope, i.e., $A = f_1(t_1)/f_0(t_0) = \max(f_1(t))/\max(f_0(t))$. 

We assume plane-wave propagation between antennas and estimate the attenuation constant, $\alpha_{\text{test}}$, and phase constant, $\beta_{\text{test}}$, for the material under test from $\Delta t$ and $A$ as follows:
\begin{equation}
	\label{alpha_eq}
	\alpha_{\text{test}} = \alpha_{\text{cal}} - \frac{\ln A}{d}
\end{equation} 
\begin{equation}
	\label{beta_eq}
	\beta_{\text{test}}= \beta_{\text{cal}} + \omega \frac{\Delta t}{d} 
\end{equation}
Here, $\omega$ is the angular frequency of the carrier or center frequency of the pulse and $d$ is the shortest propagation path length through the medium (as indicated in Fig. \ref{fig_eq_cal}). The attenuation constant, $\alpha_{\text{cal}}$, and phase constant, $\beta_{\text{cal}}$, for the calibration medium of air or water, are calculated from the known complex permittivity at the carrier or center frequency of the pulse.
The unknown dielectric properties of the non-magnetic material under test are subsequently obtained from the attenuation and phase constants calculated from \eqref{alpha_eq} and \eqref{beta_eq} using the following well-known relationships \cite{balanis_ch4} :
\begin{equation}
	\label{eps_eq}
	\epsilon_{\text{r}} = \frac{\beta_{\text{test}}^2 - \alpha_{\text{test}}^2}{\omega^2\mu_0 \epsilon_0 } 
\end{equation}  
\begin{equation}
	\label{sig_eq}
	\sigma_{\text{eff}} = \frac{2 \alpha_{\text{test}} \beta_{\text{test}}}{\omega \mu_0}
\end{equation}
where $\epsilon_0$ and $\mu_0$ are the permittivity and permeability of free space, respectively.  

The technique presented above builds on the transmission measurement technique presented by Bourqui and Fear for bulk dielectric permittivity estimation \cite{bourqui_system_2016}. Both assume plane-wave propagation equations and make use of a calibration medium. However, the technique presented here provides an estimation of effective conductivity in addition to relative permittivity. We note that the combination of \eqref{beta_eq} and \eqref{eps_eq} reduces to the equation reported in \cite{bourqui_system_2016}:
\begin{equation}
	\epsilon_{\text{r}} = (1+\frac{c\Delta t}{d})^2 
\end{equation}  
when the test material is assumed to be lossless (i.e. $\alpha_{\text{test}}=0$) and the calibration medium is air.

\section{Experimental Methods}
\subsection{Transmission Measurement System for Bulk Dielectric Properties Estimation}
\begin{figure}[t]
\centering
\includegraphics[width=\columnwidth]{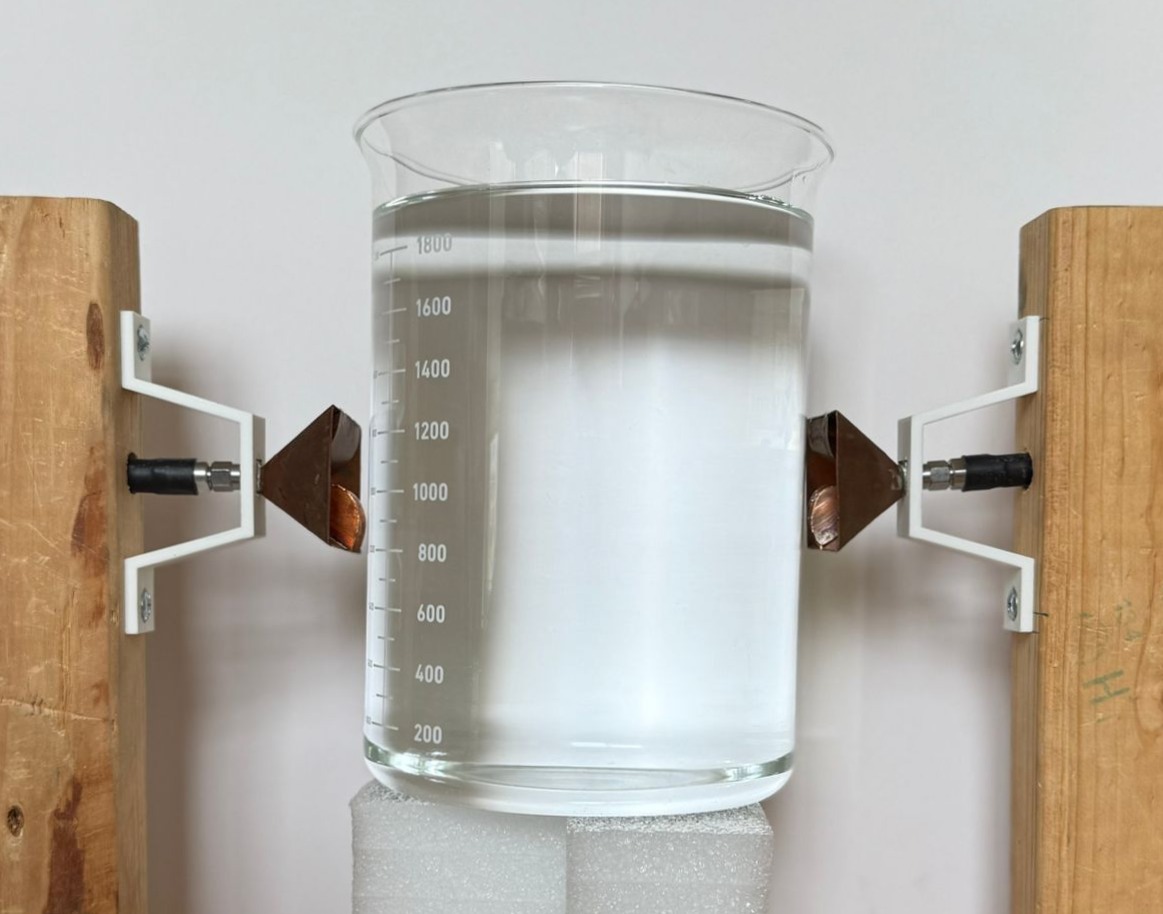}
\raggedleft
\includegraphics[width=2.8in]{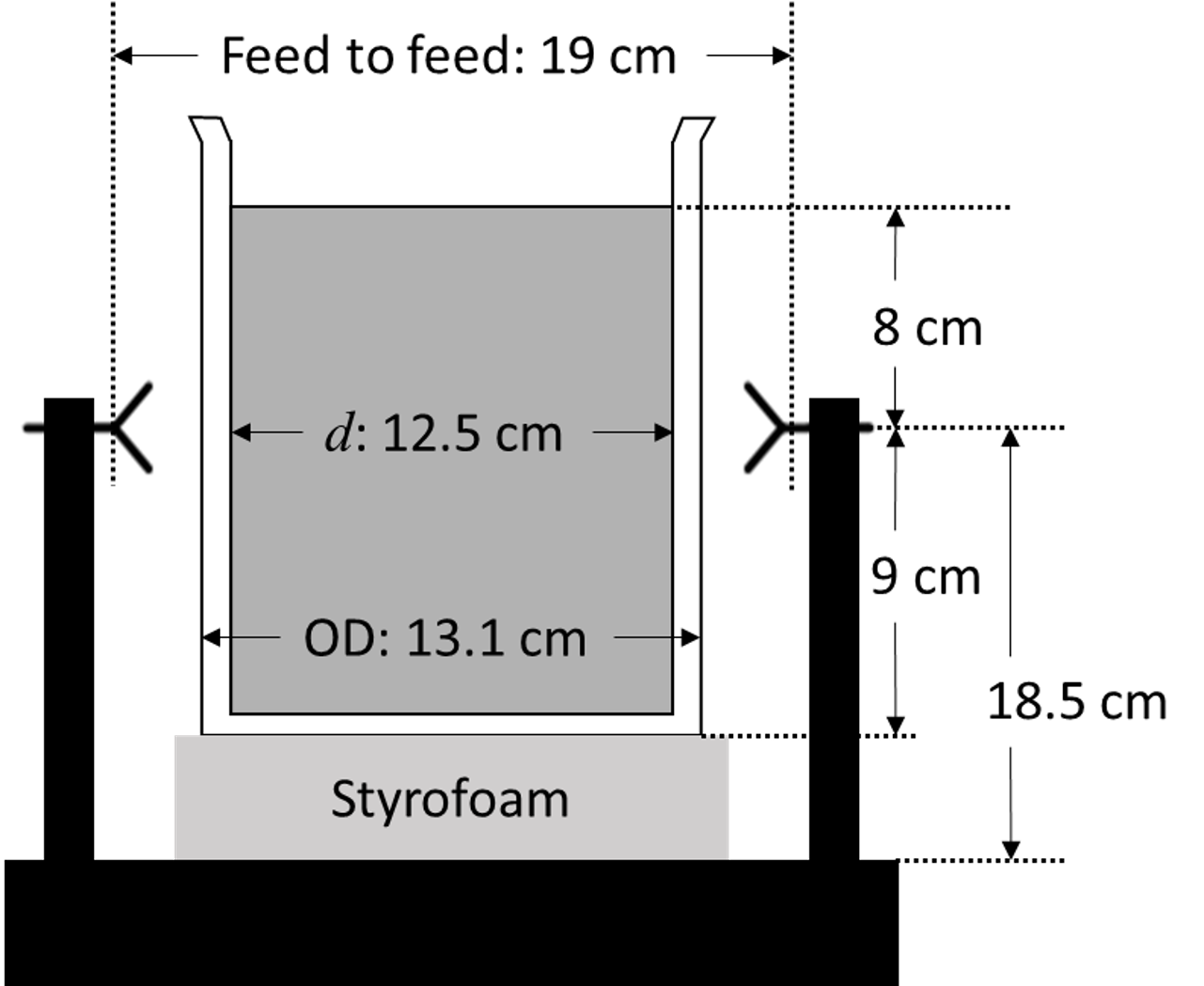}
\caption{Transmission measurement configuration. Top: photo showing a beaker containing the material under test and the pair of miniaturized wideband horn antennas positioned on either side for acquiring transmission measurements. Bottom: diagram of the vertical cross-section with relevant dimensions.}
\label{fig_tx_photo_diagram}
\end{figure}

We investigated the performance of the dielectric properties estimation technique presented in Section II using the transmission measurement configuration shown in Fig. \ref{fig_tx_photo_diagram}. A two-port Keysight N5221A vector network analyzer (VNA), not shown, is connected via phase-stable coaxial cables to the pair of miniaturized horn antennas positioned on opposite sides of a glass beaker filled with the material under test, a binary-mixture liquid described in detail below in Section III-C. The antennas are positioned in stationary wood antenna stands with a feed-to-feed separation of 19 cm and an antenna height above the measurement table of 18.5 cm. 
The calibration plane for the transmission measurement setup is defined at the end of the phase stable cables using an Agilent N4433A electronic calibration module. We recorded $S_{21}$ measurements over the frequency range from 0.1 to 3 GHz with a step size of 10 MHz resulting in 291 frequency points. The internal averaging factor on the VNA was set to 4. We determined the measurement noise floor to be approximately -100 dB.

\begin{figure} [t]
\centering
\includegraphics[height=2.25in]{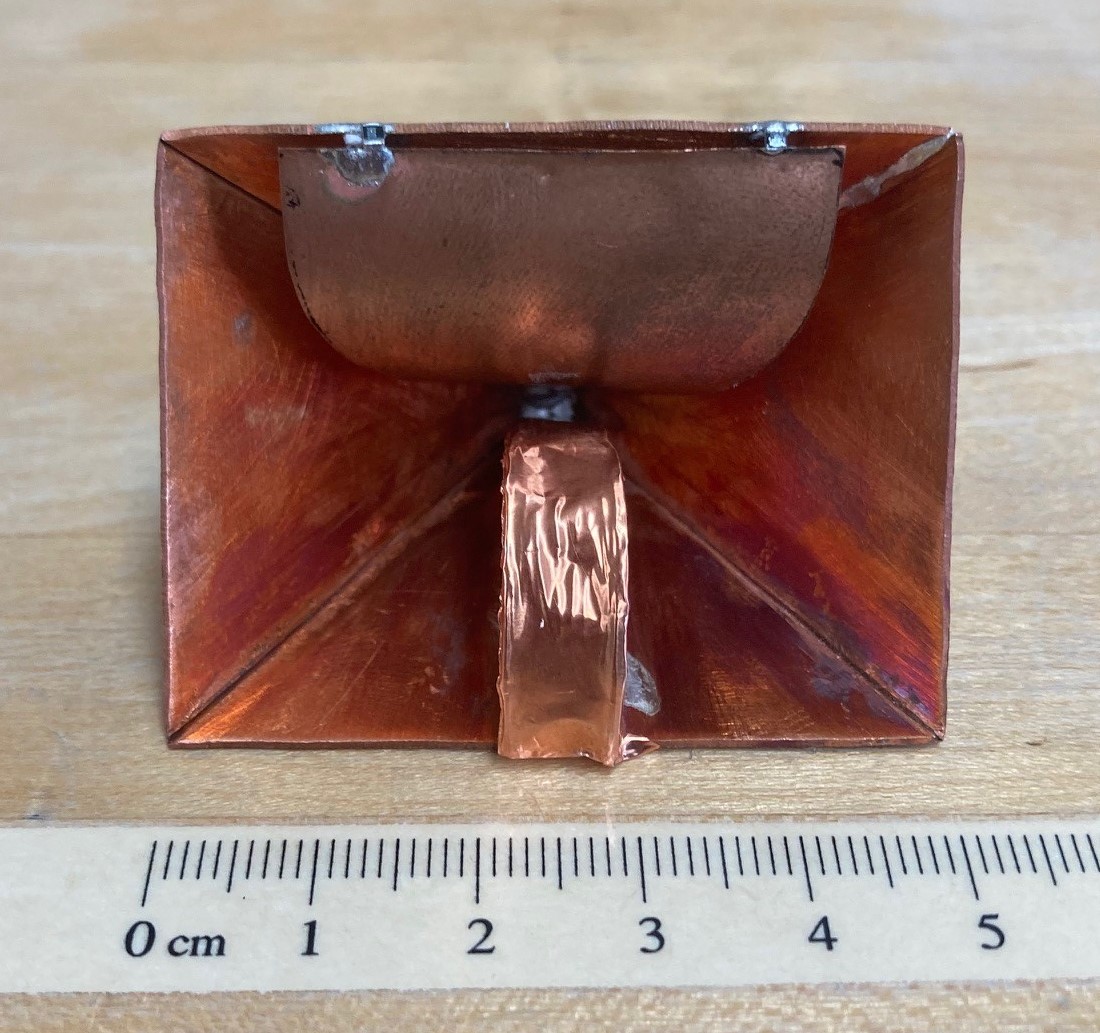}
\caption{Photo of the aperture of the custom miniaturized horn antenna used in the transmission measurement system of Fig. \ref{fig_tx_photo_diagram}. Adjacent ruler is marked in units of centimeters.}
\label{fig_antPhoto}
\end{figure}
\begin{figure} [t]
\centering
\includegraphics[width=\columnwidth]{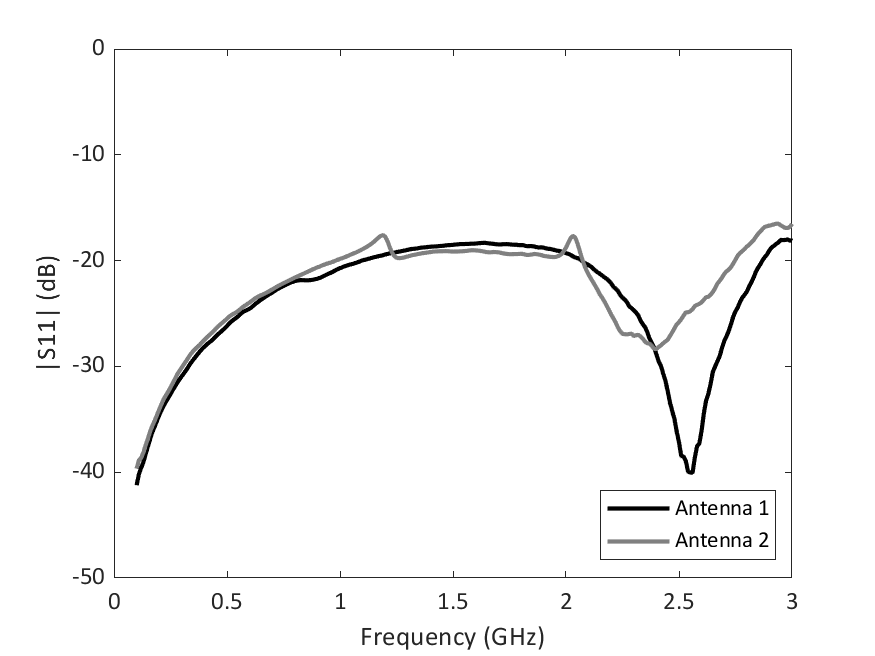}
\caption{Measured reflection coefficients for each horn antenna.}
\label{fig_antS11}
\end{figure}

The miniaturized horn antenna design is based on the ridged pyramidal horn with a curved launching plane presented in \cite{li_numerical_2003}. Fig. \ref{fig_antPhoto} shows a photo of one of the fabricated antennas. The antennas were simulated in CST Studio to confirm the desired performance characteristics before fabrication. The dimensions presented in \cite{li_numerical_2003} were scaled up by a factor of two, resulting in a $5\,\text{cm} \times 4\,\text{cm}$ aperture. This scaling increased the gain while retaining a sufficiently compact footprint.  The side walls of the pyramidal horn structure were constructed using 1.2-mm-thick copper sheet. The ridge was constructed using copper tape on 1.2-mm-thick copper supports to reduce weight and materials cost. The launching plane was constructed using 0.2-mm-thick copper sheet. The measured reflection coefficients for each of the two antennas, as shown in Fig. \ref{fig_antS11}, illustrate the wideband performance of the antenna around 1.5 GHz, the center frequency of the pulse used in the experiments presented here. The small differences in $S_{11}$ measurements between the two antennas are attributed to fabrication tolerances.

\subsection{Direct Dielectric Spectroscopy Measurements for Ground Truthing}

Dielectric spectroscopy measurements of the material (liquid) under test were performed to obtain ground-truth data for evaluating the accuracy of the properties estimated via the transmission measurement technique.  We conducted direct dielectric properties measurements of the materials under test rather than relying on dielectric properties models reported in the literature (e.g., \cite{haldes_temperature-_2025, ellison_permittivity_2007}) for the selected materials in this study to minimize uncertainties in the reference data used for our performance evaluations. We dedicated a second Keysight N5221A VNA for this purpose and performed the dielectric properties measurements from 0.1 to 3 GHz using the Keysight N1501A dielectric probe kit with a slim-form (2.2-mm diameter) open-ended coaxial probe. The temperature of the test liquid was measured using two Neoptix fiber-optic temperature probes. 

The slim-form dielectric probe was calibrated using the commercial Keysight dielectric probe kit software which implements the standard open, short, water calibration method. The temperature of the water used in the probe calibration process ranged from 20.6$^\text{o}$C to 21.6$^\text{o}$C across measurement days depending on the room temperature. Once calibrated, the uncertainty in dielectric spectroscopy measurements performed with the slim-form probe is $\pm 10\%$ of the complex permittivity magnitude \cite{keysightWeb}. The temperature probes were calibrated to 0.1$^\text{o}$C using a standard thermometer.

\subsection{Experimental Testbed: Materials Under Test}

\begin{figure*}[t]
\centering
\includegraphics[width=\columnwidth]{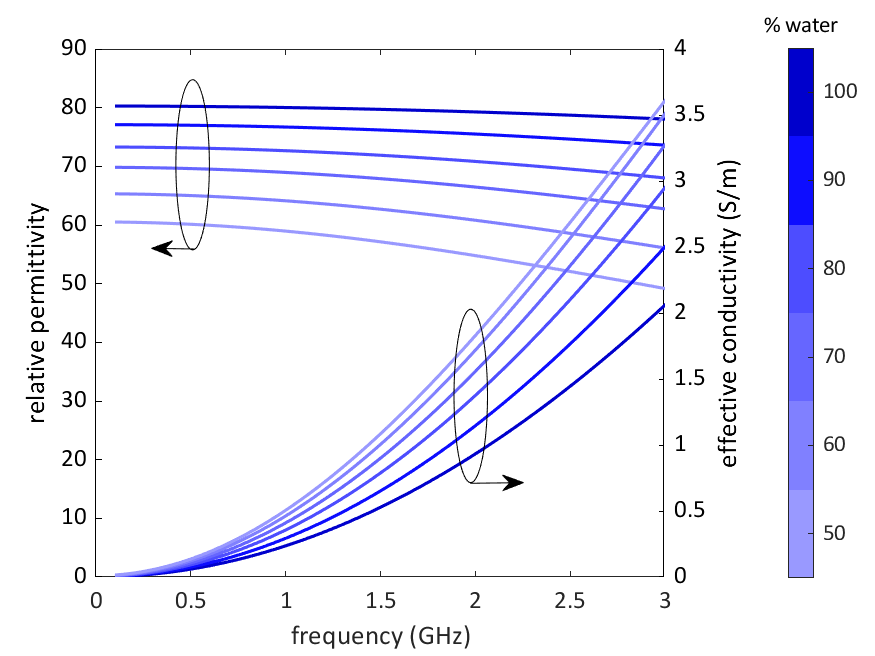}
\includegraphics[width=\columnwidth]{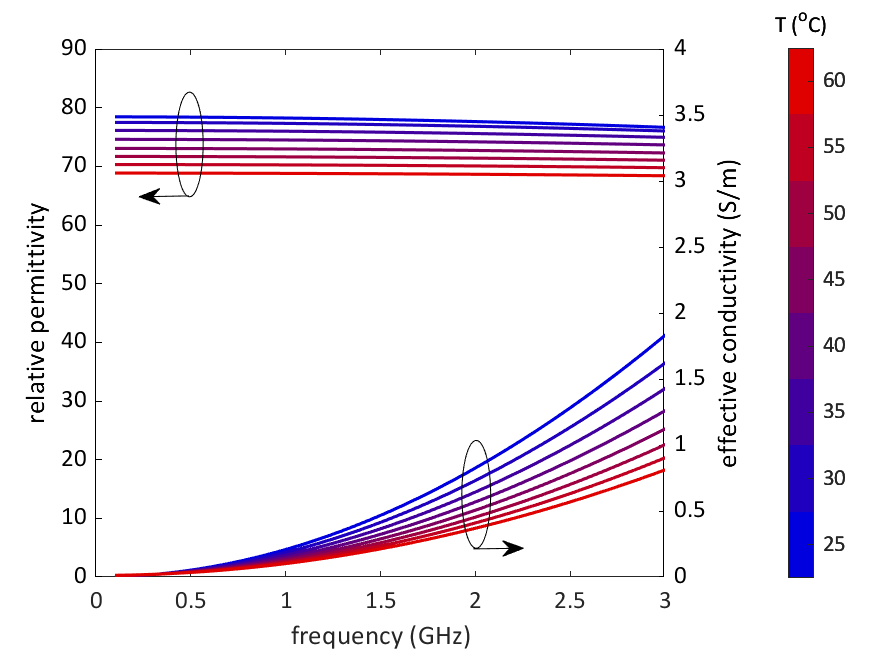}
\caption{Ground-truth relative permittivity (left axes) and effective conductivity (right axes) of the materials under test used in the experimental testbeds. Left graph shows the properties for six binary mixtures of water and methanol at room temperature, 21$^\text{o}$C, from 100\% water (darker blue) to 50\% water (light blue) with color indicating mixture percentage. Right graph shows the properties for 100\% water at eight temperatures from 25$^\text{o}$C (blue) to 60$^\text{o}$C (red) with color indicating temperature.}
\label{fig_dielectricprops}
\end{figure*}

We evaluated the performance of the transmission measurement technique on homogeneous binary mixtures of water and methanol. We created two sets of testbeds that encompassed a wide range of dielectric properties by (a) varying the mixture percentage while keeping temperature constant and (b) varying temperature for a fixed mixture percentage. We denote these two testbed suites as temperature-constant (for single temperature, varying mixture percentages) and temperature-variable (for varying temperature, single mixture percentage) throughout the remainder of this paper. 
We mixed 100\%, 90\%, 80\%, 70\%, 60\%, and 50\% deionized water with HPLC-grade methanol in units of 2L. The liquid portions were measured using graduated cylinders and the mixtures were stored in 2L Pyrex beakers covered with parafilm. At the start of each measurement day, the pre-made mixtures were manually stirred with a glass rod to ensure the homogeneity of each material under test.

The ground-truth dielectric properties of these mixtures, measured using the method described in Section III-B, are plotted in Fig. \ref{fig_dielectricprops} for the six mixture percentages of the temperature-constant testbed suite (left) and for the eight temperatures of the temperature-variable testbed suite (right). In the left graph of Fig. \ref{fig_dielectricprops}, the transition from dark blue to light blue indicates decreasing water percentage in the binary mixtures at room temperature (21$^\text{o}$C). In the right graph of Fig. \ref{fig_dielectricprops}, the transition from blue to red indicates increasing temperature for 100\% water. These graphs show the mean dielectric properties across four measurement days with either seven measurements per day (left graph) or one measurement per day (right graph) for a given test mixture. Therefore, a single mixture percentage or temperature curve in Fig. \ref{fig_dielectricprops} represents the mean of a total of 28 distinct measurements (left) or four distinct measurements (right). A larger number of distinct measurements of the temperature-constant (variable composition) mixtures was conducted for reasons described in Section III-D. 

We confirmed the dielectric homogeneity of each material under test by analyzing variability within and across measurement days. We define frequency-dependent variability as the absolute difference between an individual dielectric spectroscopy measurement and the mean across all dielectric spectroscopy measurements for a given material under test. For the temperature-constant testbed suite, the mean of this variability metric across measurement frequencies and mixture percentages was 0.38 units for relative permittivity and 0.04 S/m for effective conductivity. For the temperature-variable testbed suite, the mean of this variability metric across measurement frequencies and temperatures was 0.42 units for relative permittivity and 0.04 S/m for effective conductivity. The low variability across dielectric spectroscopy measurements confirmed the desired dielectric homogeneity in the testbeds, both within and across measurement days.

The 2-L beakers are rated with an outer diameter (OD) of 13.0-13.1 cm and a glass-wall thickness between 2.7 and 3.0 mm. We calculated the inner diameter from the OD and glass thickness. This yields a value for the shortest propagation path through the medium ($d$) in the range of 12.40-12.56 cm. We assume $d=12.5$ cm in this study. We note that the limited precision in the beaker dimensions results in a small degree of uncertainty in the value of $d$ used in the equations for estimating the dielectric properties. 

\subsection{Experimental Protocol for Data Acquisition and Sample Transmission Signals}
\begin{figure}[t]
\centering
\includegraphics[width=\columnwidth]{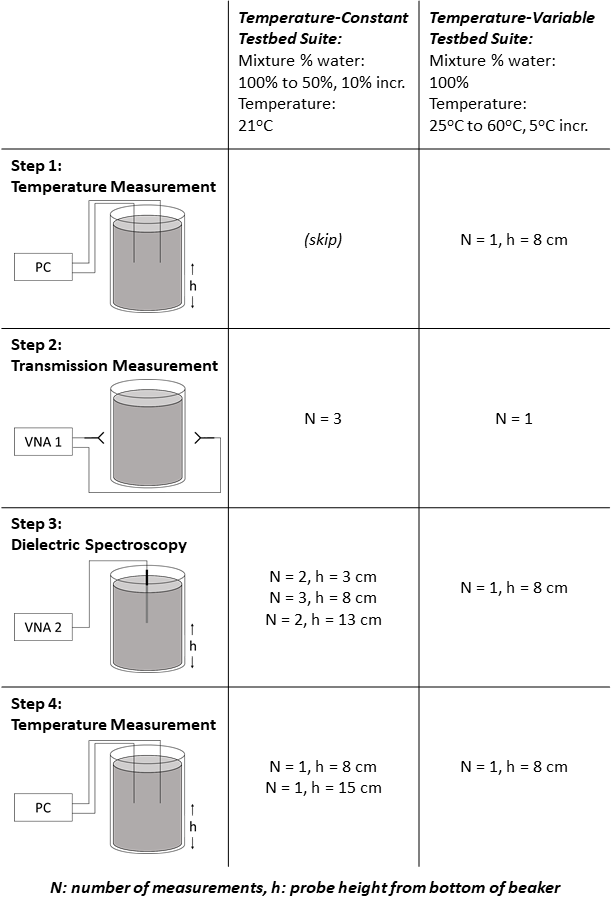}
\caption{Measurement protocols for the temperature-constant testbed suite and the temperature-variable testbed suite. One complete measurement set comprises the measurements of Step 1 (temperature-variable testbed only) and Steps 2 through 4 (both testbed suites). Number of measurements, N, and probe height, h, are indicated for each measurement step. Probe height, h, is defined in terms of the location of the tip of the probe relative to the bottom of the beaker. }
\label{fig_prot}
\end{figure}

Fig. \ref{fig_prot} presents the protocol we used for performing each set of measurements, which comprised transmission measurements and ground-truthing dielectric spectroscopy/temperature measurements across four steps (left column).  Four sets of measurements were performed over a period of four days (one set per day) for each material under test in the temperature-constant testbed suite (middle column) and the temperature-variable testbed suite (right column). The VNAs were calibrated at the start of each day of measurements. Steps 1, 3, and 4 are only for the purpose of performance evaluation and are not inherent to the estimation technique. 

\subsubsection{Temperature-constant testbed suite} We performed all measurements at room temperature for each of the six binary mixtures. Room temperature varied between 20-22$^\text{o}$C across the four measurement days, with an average temperature of 21$^\text{o}$C. For each measurement day, the variability in mixture temperature across all six mixtures was less than 0.5$^\text{o}$C. As detailed in the middle column of Fig. \ref{fig_prot}, we conducted three transmission measurements, followed by seven dielectric spectroscopy measurements, and finally two temperature measurements for each mixture percentage each day over a period of four days. 
For the transmission measurements, the beaker containing the mixture under test was removed from the setup and replaced back into the setup before each of the three transmission measurements to include effects of uncertainty in the positioning of the beaker between the two antennas. Dielectric spectroscopy measurements were performed at three different heights in the beaker to confirm dielectric homogeneity throughout each mixture. Temperature measurements were performed with each of the two fiber-optic probes. The measurement height of the temperature probes was limited by the probe length as the attached cables could not be submerged in the liquid. The difference in measured temperature between the two probes, each at two heights, was on the order of 0.1$^\text{o}$C. The consistency across multiple temperature measurements confirmed the isothermic nature of the mixture.

\subsubsection{Temperature-variable testbed suite} We selected 100\% water as the single mixture testbed and performed measurements over increasing temperature in increments of 5$^\text{o}$C from 25$^\text{o}$C to 60$^\text{o}$C. As detailed in the right column of Fig. \ref{fig_prot}, for each set of measurements at a specific temperature, we conducted a single temperature measurement to establish that the desired temperature had been reached, then a single transmission measurement, followed by a single dielectric measurement, and finally an additional single temperature measurement. For each temperature setting, one set of measurements was conducted once per day over four days. We reduced the number of measurements in each measurement set for the temperature-variable testbed suite to minimize the temperature change within the material under test over the course of a complete measurement set. 
The 100\% water mixture was heated using a hot plate, with both temperature probes inserted at a fixed height ($\text{h}$) of $8$ cm above the bottom of the beaker. When the temperature probes recorded a measurement within 0.5$^\text{o}$C of the desired measurement temperature, the beaker was removed from the hot plate, the liquid was stirred to achieve uniform temperature (and therefore homogeneous dielectric properties) throughout the beaker, and the beaker was placed into the transmission measurement and dielectric spectroscopy measurement setups. The temperature variation between the initial and final measurement within a complete measurement set increased as the liquid was heated to higher temperatures due to the increasing temperature differential between the test liquid and the room. The temperature variation was less than 0.1$^\text{o}$C for the 25$^\text{o}$C measurement and 0.5$^\text{o}$C for the 60$^\text{o}$C measurement.

\begin{figure*}[t]
\centering
\includegraphics[width=.66\columnwidth]{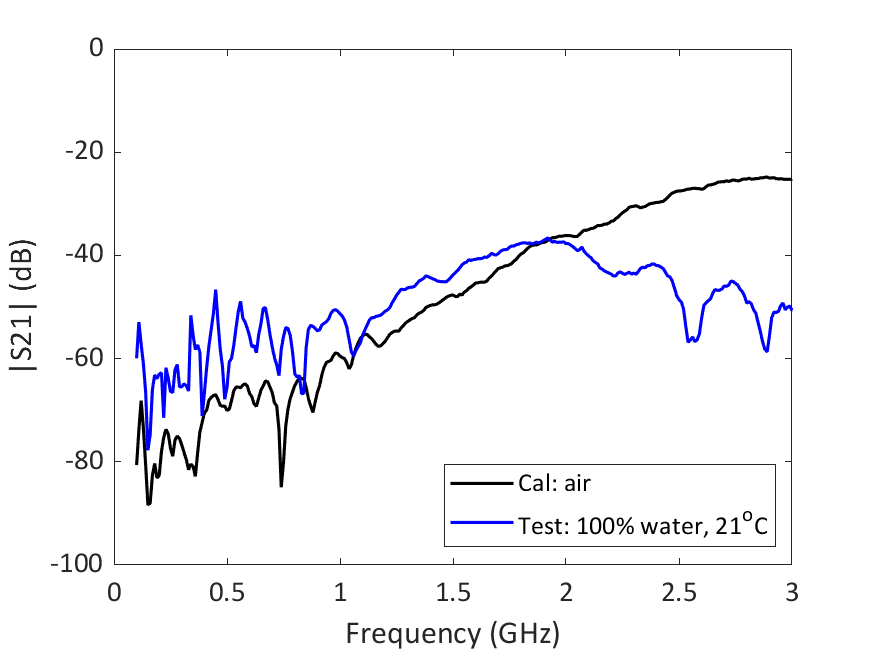}
\includegraphics[width=.66\columnwidth]{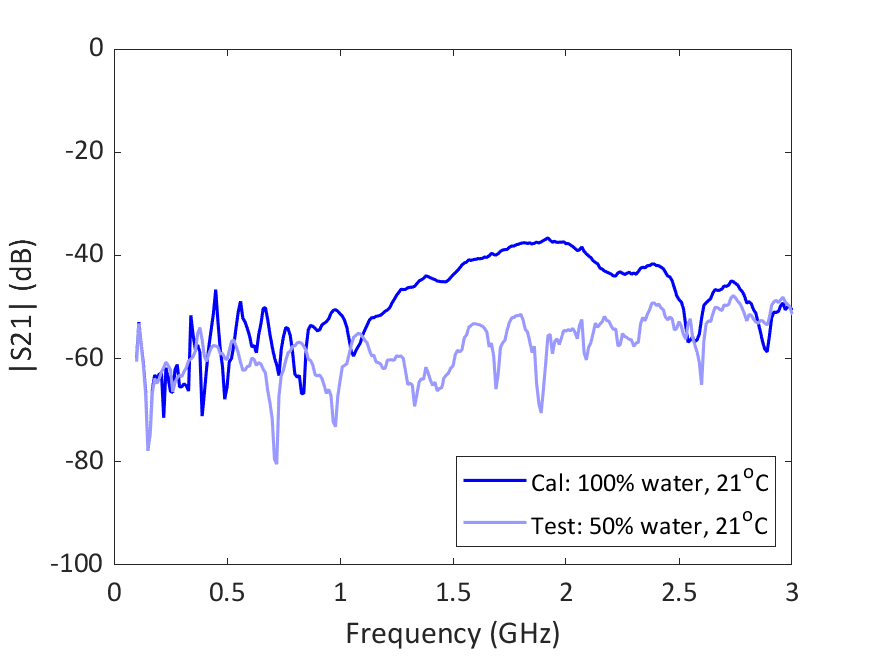}
\includegraphics[width=.66\columnwidth]{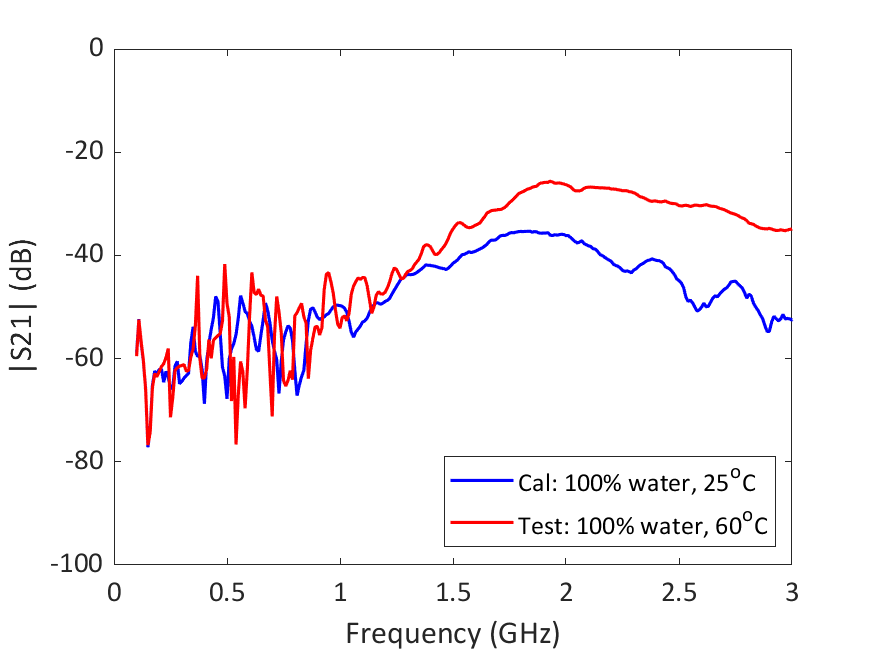}
\includegraphics[width=.66\columnwidth]{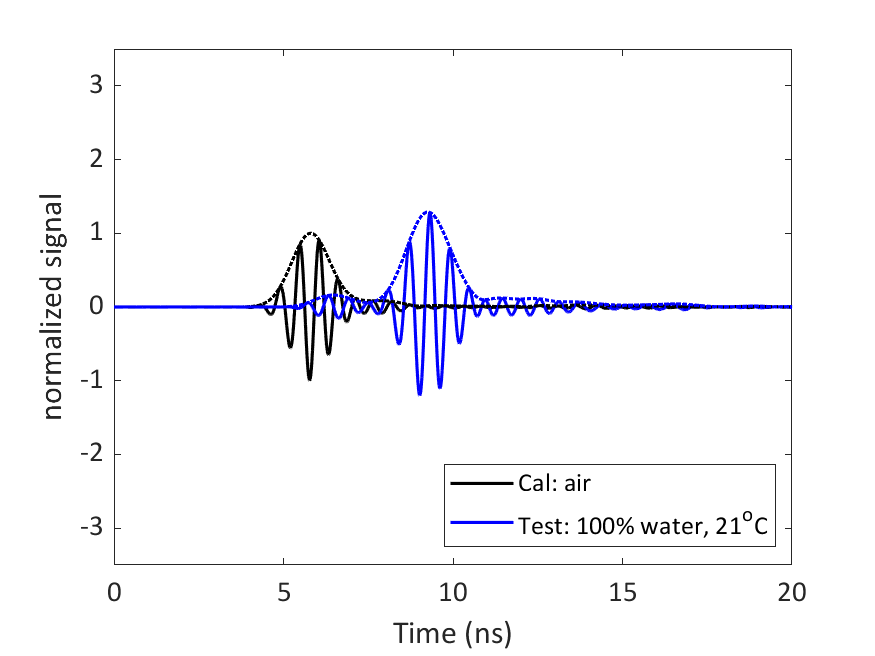}
\includegraphics[width=.66\columnwidth]{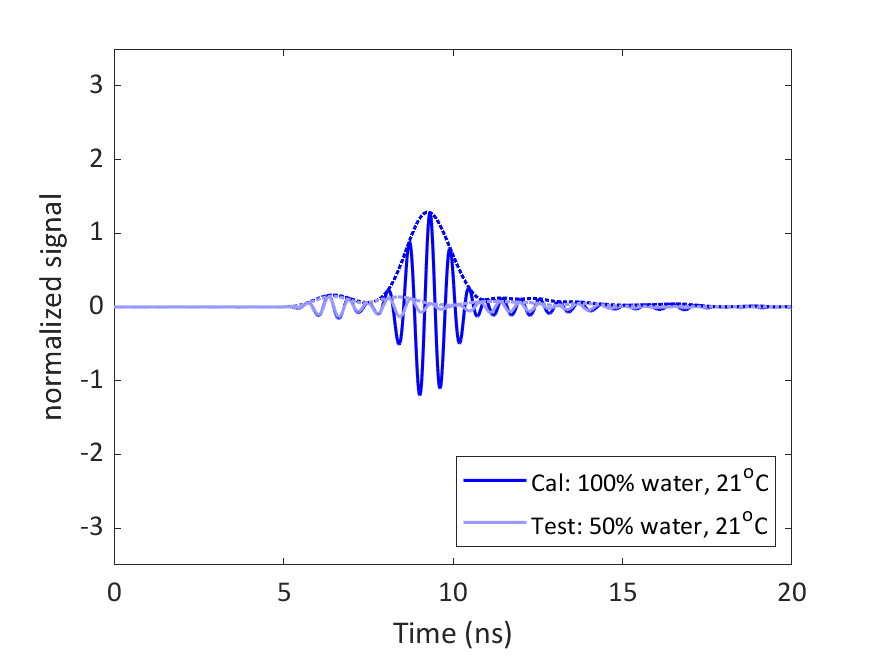}
\includegraphics[width=.66\columnwidth]{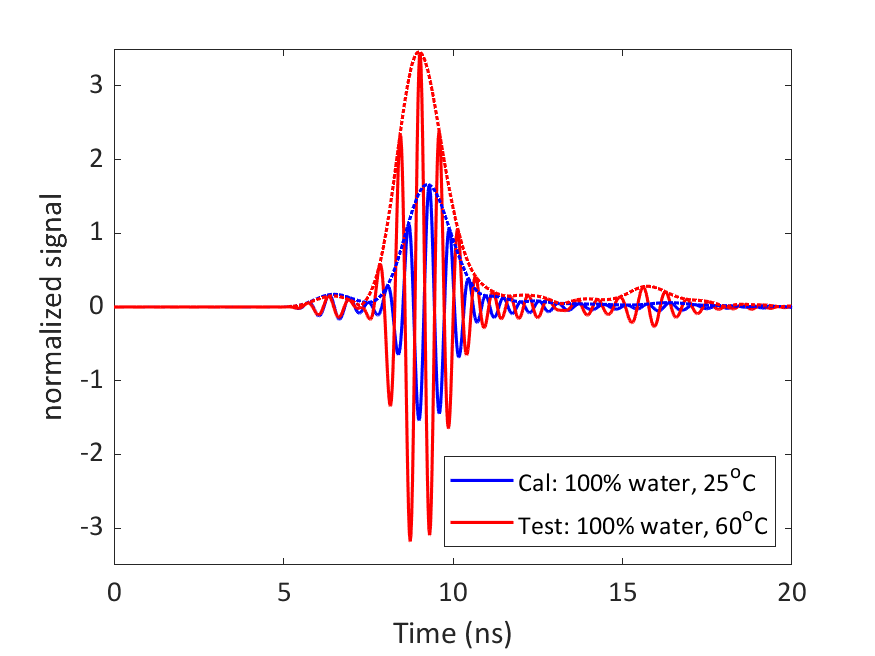}
\caption{Transmission measurements in frequency domain (top) and time domain (bottom) for three pairs of test and calibration media. Time-domain signals are normalized to the peak amplitude of the received pulse in the air-based calibration measurement. The envelopes of the time-domain signals are included as dotted curves. Color indicates the testbed material using the same scheme as Fig. \ref{fig_dielectricprops}.}
\label{fig_sampleS21}
\end{figure*}

Sample ${S_{21}}$ test and calibration transmission measurements for three selected materials under test and two calibration media are shown in Fig. \ref{fig_sampleS21}. The frequency-dependent magnitudes of $S_{21}$ are shown in the top row and the synthesized time-domain signals are shown in the bottom row. The time-domain signal used to synthesize transmitted pulses from the measured $S_{21}(\omega)$ is a modulated Gaussian pulse with a center frequency of 1.5 GHz and a pulse duration of 1.5 ns, corresponding to a full $1/e$ bandwidth of approximately 850 MHz. In the bottom row of Fig. \ref{fig_sampleS21}, the time-domain signals are normalized to the maximum amplitude of the signal in the air measurement. The envelopes of the time-domain signals are included as dotted curves.

\subsection{Modified Transmission Measurement Setup}

In the derivations of \eqref{alpha_eq} and \eqref{beta_eq}, we assume that the wave propagates through the material under test over the distance $d$. Since we use the peak amplitudes of the envelope of the time-domain signals to determine $\Delta t$ and $A$, we are inherently assuming that the amplitude of the wave that propagates through the test medium exceeds the amplitude of waves that propagate along any other path. However, for certain lossier materials under test, the signal transmitted between antennas over a longer physical distance outside the material under test may have the largest amplitude and/or not be distinctly separated in time from the signal transmitted through the material under test. 

\begin{figure}[t]
\centering
\includegraphics[width=2.8in]{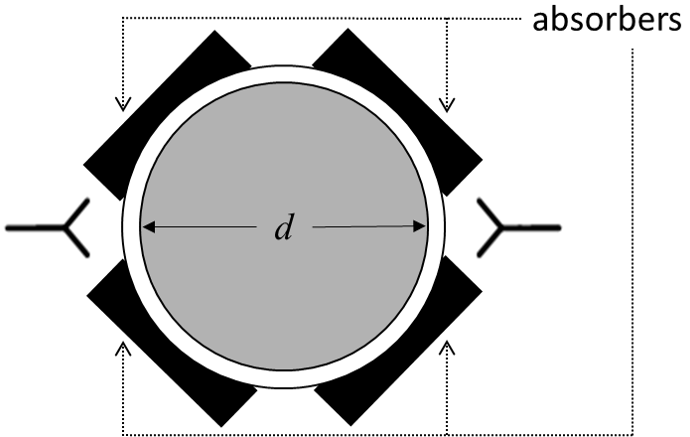}
\caption{Diagram showing the top-view of a modified transmission measurement setup with planar absorbing foam sheets (``absorbers") surrounding the beaker containing the material under test.}
\label{fig_abs}
\end{figure}

For this reason, we explored a modified setup to isolate the desired signal that propagates along $d$ through the test medium from any undesired signals that propagate around the beaker or along other paths. 
A top view of the modified experimental setup is shown in Fig. \ref{fig_abs}. Planar microwave absorbing foam sheets are positioned equidistantly around the beaker and absorb waves propagating outside of the beaker. The four planar absorbers are each 8.5 cm x 2.5 cm x 17 cm. The absorbers are attached using cable ties and are slightly compressed to achieve good contact with the beaker. At a frequency of 1.5 GHz, the reported insertion loss is -18 dB \cite{planarAbs}.
Measurement sets with this modified experimental setup are performed for the temperature-constant testbed suite following the measurement protocols outlined in Fig. \ref{fig_prot}. The presence of the absorbing foam increases the time required to position the beaker between the antennas. This additional handling time precludes use of the temperature-variable testbed suite.

\section{Results}
In this section, we present the estimated dielectric properties of the binary mixtures obtained using the standard transmission measurement setup of Fig. \ref{fig_eq_cal} and compare performance for the two calibration scenarios. We analyze the accuracy using the error metrics given in \cite{keysightWeb}:
\begin{align}
\label{deqn_ex3}
\epsilon'_{\text{error}} [\%] = \frac{\epsilon'_{\text{estimated}} - \epsilon'_{\text{reference}} }{|\epsilon_{\text{reference}}| } \\
\label{deqn_ex4}
\epsilon''_{\text{error}} [\%] = \frac{\epsilon''_{\text{estimated}} - \epsilon''_{\text{reference}} }{|\epsilon_{\text{reference}}| }
\end{align}
where $\epsilon = \epsilon' - j \epsilon''$. Here the reference values refer to the ground-truth dielectric properties measurements (Fig. \ref{fig_dielectricprops}). We also present results using the modified transmission setup of Fig. \ref{fig_abs} to elucidate the cause of performance degradations for the most lossy material under test.

\begin{figure*}[t]
\centering
\includegraphics[width=\columnwidth]{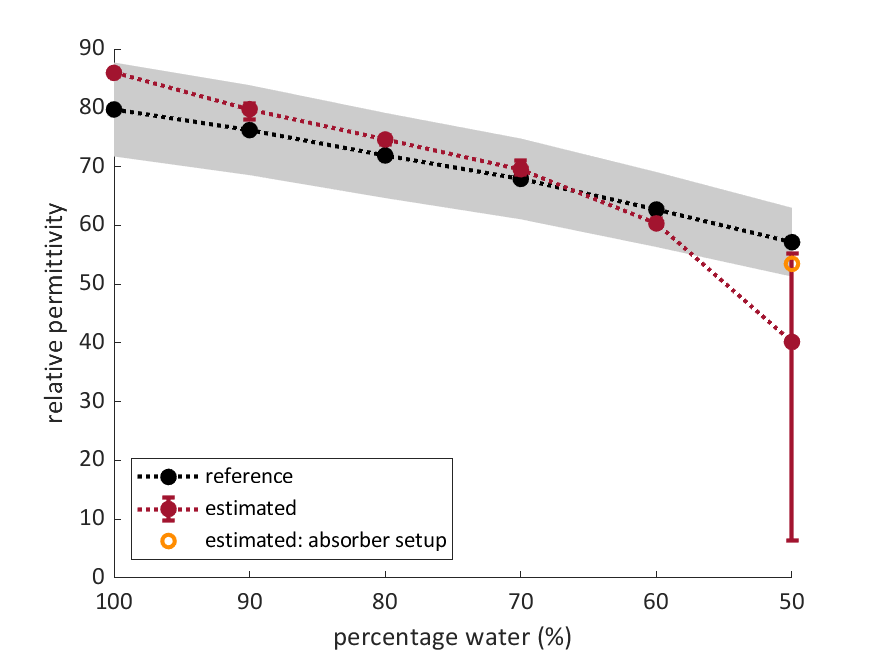}
\includegraphics[width=\columnwidth]{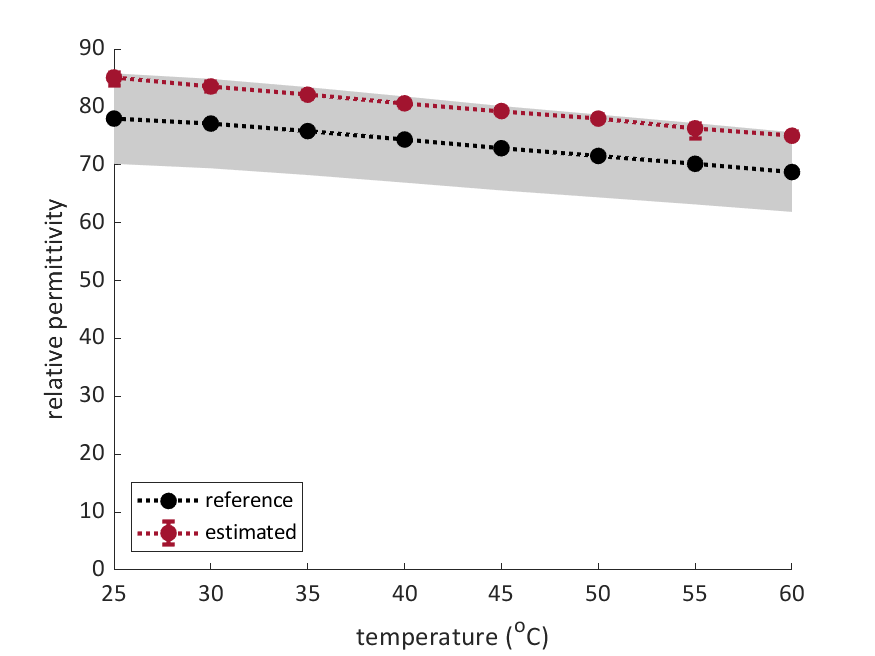}
\caption{Estimated relative permittivity of binary mixtures of water and methanol as a function of \% water for room temperature measurements (left) and as a function of temperature for the 100\% water measurements (right) \textit{when using air as the calibration medium}. The reference (ground-truth) permittivity is shown in black with gray bands indicating the range of uncertainty due to limitations of the dielectric probe precision as defined in \cite{keysightWeb}. Estimated relative permittivity of the 50\% water mixture with absorbers surrounding the beaker (Fig. \ref{fig_abs}) is indicated with a hollow orange circle.}
\label{fig_aircalresults}
\end{figure*}

\begin{table*}[!b]
\centering
\caption{Mean percent error of the dielectric properties of binary mixtures of water and methanol estimated using the transmission measurement technique with air or water as the calibration medium.}
\newcolumntype{C}[1]{>{\centering\arraybackslash}p{#1}}
\renewcommand{\arraystretch}{1.3}
\setlength{\tabcolsep}{0pt}

\newlength{\cc}     
\newlength{\cT}   
\newlength{\cB}   

\setlength{\cc}{1.5cm}
\setlength{\cT}{1.68cm}
\setlength{\cB}{1.26cm}

\begin{tabular}{C{\cc} C{\cc} !{\vrule width 1pt} C{\cT} C{\cT} C{\cT} C{\cT} C{\cT} C{\cT}}
\multicolumn{2}{c}{\textbf{}} & \multicolumn{6}{c}{\textbf{Binary Mixtures Under Test with Variable \% Water  (Temperature Fixed at 21$^\text{o}$C)}} \\

& & \textbf{100\%} & \textbf{90\%} & \textbf{80\%} & \textbf{70\%} & \textbf{60\%} & \textbf{50\%} \\
\Xhline{1pt} 
\multirow{1}{*}{Cal: air} & $\epsilon'$  & 7.79\% & 4.68\% & 3.75\% & 2.42\% & \mbox{-3.71}\% & \mbox{-28.96}\%  \\
\hline
\multirow{2}{*}{Cal: water} & $\epsilon'$  & 0\% & \mbox{-3.30}\% & \mbox{-4.56}\% & \mbox{-6.21}\% & \mbox{-12.57}\% & \mbox{-36.67}\% \\
& $\epsilon''$ & 0\% & 0.56\% & 0.76\% & 0.72\% & 0.50\% & \mbox{-4.51}\% \\
\end{tabular}

\vspace{10pt} 

\begin{tabular}{C{\cc} C{\cc} !{\vrule width 1pt} C{\cB} C{\cB} C{\cB} C{\cB} C{\cB} C{\cB} C{\cB} C{\cB}}
\multicolumn{2}{c}{\textbf{}} & \multicolumn{8}{c}{\textbf{Binary Mixtures Under Test with Variable Temperature (\% Water Fixed at 100) }} \\

& & \textbf{25 $^\text{o}$C} & \textbf{30 $^\text{o}$C} & \textbf{35 $^\text{o}$C} & \textbf{40 $^\text{o}$C} & \textbf{45 $^\text{o}$C} & \textbf{50 $^\text{o}$C} & \textbf{55 $^\text{o}$C} & \textbf{60 $^\text{o}$C} \\
\Xhline{1pt} 
\multirow{1}{*}{Cal: air} & $\epsilon'$  & 9.09\% & 8.30\% & 8.27\% & 8.40\% & 8.80\% & 9.01\% & 8.72\% & 9.13\%  \\
\hline
\multirow{2}{*}{Cal: water} & $\epsilon'$  & 0\% & \mbox{-0.76}\% & \mbox{-0.82}\% & \mbox{-0.75}\% & \mbox{-0.42}\% & \mbox{-0.27}\% & \mbox{-0.62}\% & \mbox{-0.29}\% \\
& $\epsilon''$ & 0\% & \mbox{-0.16}\% & \mbox{-0.30}\% & \mbox{-0.37}\% & \mbox{-0.71}\% & \mbox{-0.93}\% & \mbox{-0.90}\% & \mbox{-1.20}\% \\
\end{tabular}

\label{tab:wide_table}
\end{table*}

\begin{figure*}[t]
\centering
\includegraphics[width=\columnwidth]{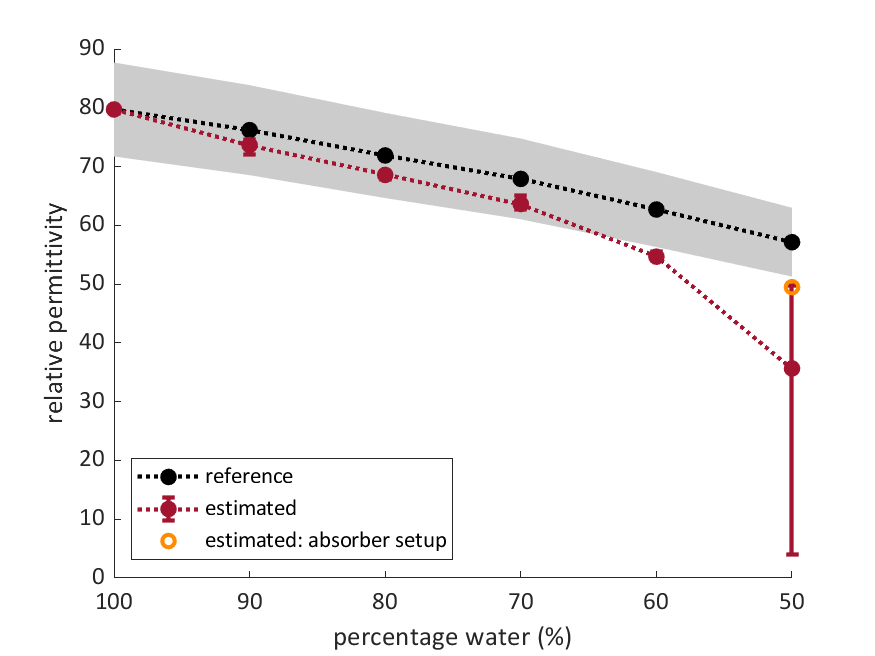}
\includegraphics[width=\columnwidth]{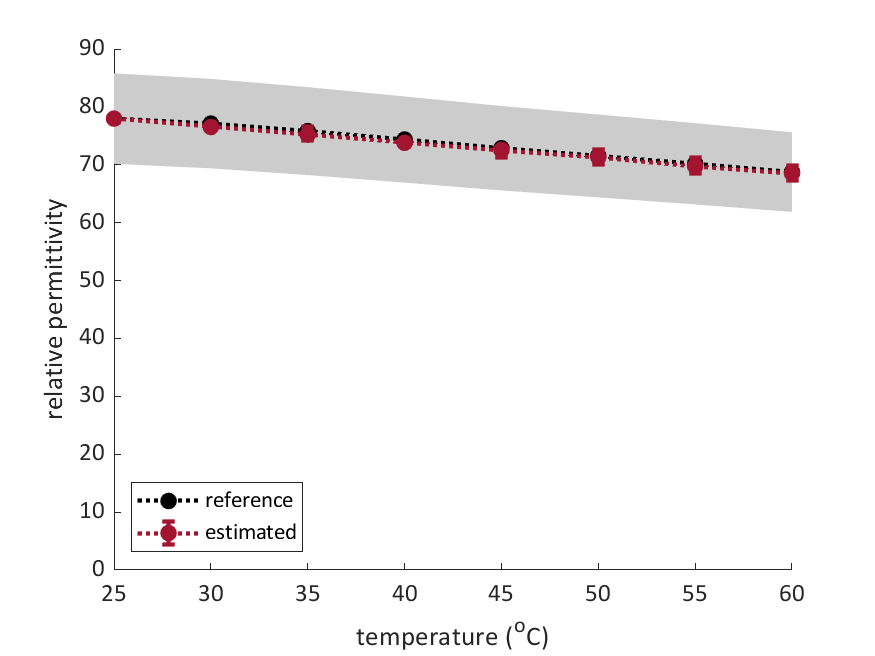}
\includegraphics[width=\columnwidth]{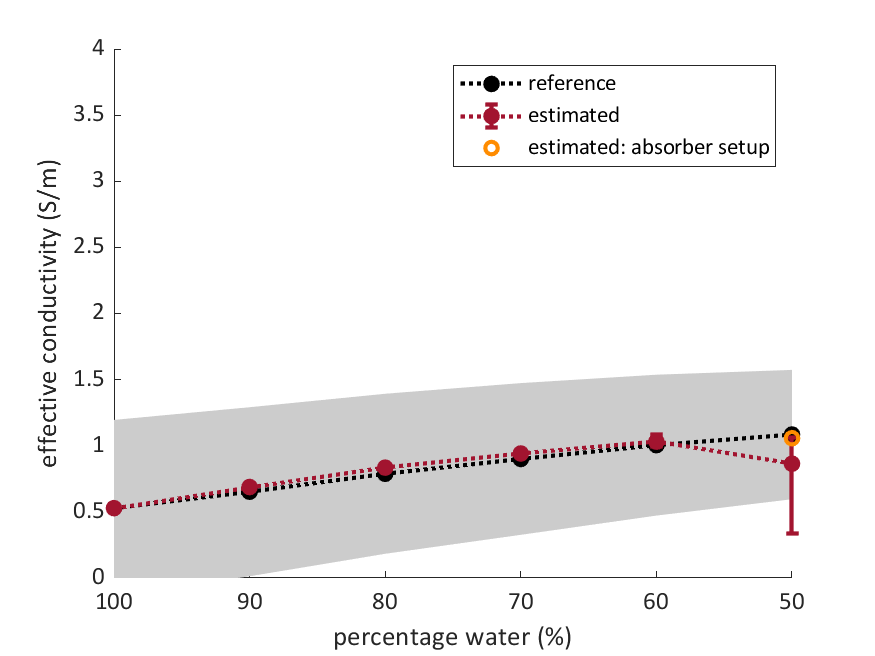}
\includegraphics[width=\columnwidth]{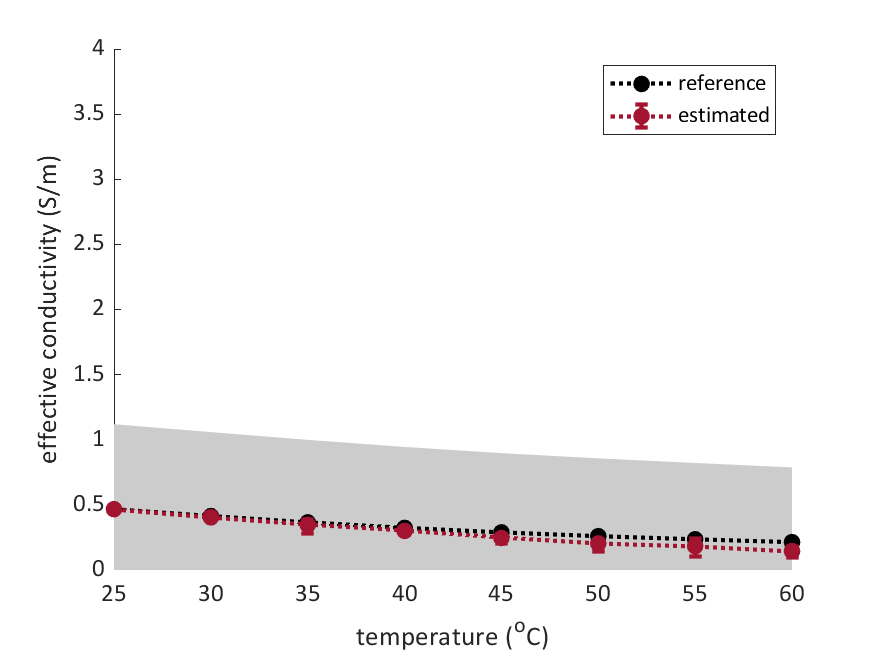}
\caption{Estimated relative permittivity (top) and effective conductivity (bottom) of binary mixtures of water and methanol as a function of \% water for room temperature measurements (left) and as a function of temperature for the 100\% water measurements (right) \textit{when using \% water at room temperature as the calibration medium}. The reference (ground-truth) dielectric properties are shown in black with gray bands indicating the range of uncertainty due to limitations of the dielectric probe precision as defined in \cite{keysightWeb}. Estimated dielectric properties of the 50\% water mixture with absorbers surrounding the beaker (Fig. \ref{fig_abs}) is indicated with a hollow orange circle (left).}
\label{fig_watercalresults}
\end{figure*}

\subsection{Results from Transmission Measurements with Air as the Calibration Medium}
Fig. \ref{fig_aircalresults} shows the relative permittivity estimation results when air is used as the calibration medium in the transmission measurement technique (Fig. \ref{fig_eq_cal}, top left).  Results for the temperature-constant testbed suite are presented on the left and results for the temperature-variable testbed suite are presented on the right. In both graphs, the estimated properties are shown in red with whiskers spanning the minimum and maximum values across the four days of measurements. The reference properties are shown in black; the gray band indicates the precision of the slim-form probe measurements as reported by Keysight \cite{keysightWeb}. This serves as the target range for estimation accuracy. The mean errors associated with the results of Fig. \ref{fig_aircalresults} are reported in the ``Cal: air" rows of Table 1. 

Aside from the 50\% water mixture, there is very little variability in the estimated relative permittivity across measurements; the whiskers are barely discernible for most of the binary mixtures. This demonstrates the repeatability and reliability of the transmission measurement technique. 
The degradation in accuracy of the dielectric estimation results for the 50\% water mixture is largely due to the wave propagation implications of its increased conductivity. The decreased estimation accuracy for this higher conductivity mixture is discussed in depth in Section IV-C; until then, we exclude the 50\% water mixture when discussing the results for the temperature-constant testbed suite.  

The results for relative permittivity estimation with air as the calibration medium serve as the performance baseline since this calibration setup is comparable to that used in other transmission-based measurement techniques (e.g., \cite{bourqui_system_2016}). For all mixtures across both testbed suites, the estimated relative permittivity is within the target accuracy range. In the temperature-constant testbed suite, the relative permittivity is overestimated for the higher water percentages and underestimated for the lower water percentages. The relative permittivity is consistently overestimated for the temperature-variable testbed suite. The mean relative permittivity error across testbeds is less than than 9\%. These low relative permittivity errors are consistent with the study reported by Mojabi et al. \cite{mojabi_microwave_2025} wherein errors in estimated relative permittivity were less than 3\% for high permittivity dielectrics (water) and less than 10\% for low permittivity dielectrics (glycerin).

The overestimation of relative permittivity is expected when using air as the calibration medium because the propagation delay through the glass beaker is not present in the calibration signal. The propagation through glass in the test measurement increases the time delay, $\Delta t$, from what it would be with only the material under test present. Therefore the phase delay, $\beta_{\text{test}}$, which is proportional to $\Delta t$, is overestimated, and consequently, the relative permittivity, as indicated by \eqref{beta_eq} and \eqref{eps_eq}. This overestimation effect is counterbalanced by the impact of increasing conductivity of the material under test as the water percentage decreases in the temperature-constant testbed suite. 

The results for effective conductivity estimation with air as the calibration medium are significantly less accurate and at times non-physical (i.e., negative $\sigma_{\text{eff}}$), and are therefore not included in Fig. \ref{fig_aircalresults} or Table I.  If we consider material loss to be the only source of attenuation of the transmitted signal, then we would expect $|S_{21,\text{test}}|$ to be less than or equal to $|S_{21,\text{cal:air}}|$. However, some of the measurements shown in Fig. \ref{fig_sampleS21} do not reflect this. The amplitude of the test signal was at times larger than the amplitude of the air calibration signal. This is due to the fact that the material under test increases the antenna directivity relative to that in the calibration environment of air. This effect is not accounted for in the definition of $A$, and it can result in $|S_{21,\text{test}}| \geq |S_{21,\text{cal:air}}|$ and, accordingly, $A \geq 1$. When this happens, \eqref{sig_eq} returns a nonphysical value. This issue precludes the use of an air calibration medium for reliably estimating the effective conductivity of the material under test.

\subsection{Results from Transmission Measurements with Water as the Calibration Medium}
Fig. \ref{fig_watercalresults} shows the estimation results when water is used as the calibration medium (Fig. \ref{fig_eq_cal}, bottom left).
The results for estimated relative permittivity are shown on the top row; effective conductivity results are shown on the bottom row. The calibration measurements for the temperature-constant testbed suite used 100\% water at 21$^\text{o}$C while the calibration measurements for the temperature-variable testbed suite used 100\% water at 25$^\text{o}$C. Therefore, the error in the estimated properties for the first material under test (100\% water mixture, 21$^\text{o}$C) in the temperature-constant testbed suite shown in the left graphs of Fig. \ref{fig_watercalresults} and the first material under test (100\% water, 25$^\text{o}$C) in the temperature-variable testbed suite shown in the right graphs is 0\%. In these cases, the test and calibration measurements are the same so the estimated dielectric properties equal the reference dielectric properties. The mean errors associated with the results of Fig. \ref{fig_watercalresults} are reported in the ``Cal: water" rows of Table 1. 

For the estimated relative permittivity results, the use of water as a calibration medium offers improved accuracy over air in all cases considered in the temperature-variable testbed suite and in most cases in the temperature-constant testbed suite. By calibrating with a setup that more closely represents the test measurement setup, i.e., wherein a beaker contains the material under test, we ensure that the calibration signal's time of arrival, $t_0$, includes the delay due to propagation through the walls of the glass beaker -- the same delay that influences the test signal's time of arrival, $t_1$. As a result, $\Delta t$ solely represents the time difference of arrival due to the dielectric properties of the test medium, as desired. The mean relative permittivity error for the temperature-variable testbed suite is consistently less than 1\%, a marked improvement over the 8-9\% error in the air calibration case. For the temperature-constant testbed suite, the error increases with decreasing water percentage and increasing effective conductivity, similar to the trend observed in Fig. \ref{fig_aircalresults}.  

The water calibration method is decidedly more accurate than the air calibration method for estimating the effective conductivity of the materials under tests in both testbed suites. The air calibration method was unable to estimate effective conductivity accurately due to algorithm assumptions that did not account for the increased antenna directivity in the presence of the material under test. However, the water calibration method avoids this issue because the increased antenna directivity due to the presence of the dielectric is present in both the test and calibration measurements. In this case, the amplitude ratio $A$ solely represents the difference in effective conductivity between the test and calibration measurements. Additionally, since the calibration measurement includes effects of reflections at the air-glass and glass-medium boundaries, there is no expected overestimation in effective conductivity due to unaccounted-for reflections. Instead, across all testbeds, the water calibration method estimates the imaginary part of complex permittivity with a maximum error less than 1\%. This corresponds to a maximum error in effective conductivity less than 0.1 S/m.

A potential source of uncertainty is present in the propagation path length $d$. Due to the difference in electrical length between air and water, the impact of this uncertainty is larger for the air calibration case than for the water calibration case. At the center frequency of our measurements, a hypothetical mismatch between the actual and assumed value of $d$ of 0.5 cm results in negligible error in the estimated relative permittivity for the water calibration. However, this level of uncertainty in $d$ results in an error of approximately 4-5 units in relative permittivity for the air calibration. In this study, the uncertainty in the beaker inner diameter, and therefore $d$, is at most 0.1 cm and therefore does not impact the accuracy of the dielectric estimation technique.

\subsection{Results from the Modified Transmission Measurement Setup}
We observed a degradation in dielectric estimation accuracy as the percentage of water decreased, with the most pronounced degradation occurring for the 50\% water mixture. The mixtures with a lower water percentage exhibit increased conductivity, decreased relative permittivity, and increased dispersion (see Fig. \ref{fig_dielectricprops}, left). Consequently, signals propagating through these mixtures have lower amplitude and arrive earlier in time than signals propagating through mixtures with a higher water percentage. 

\begin{figure}[t]
\centering
\includegraphics[height=2.25in]{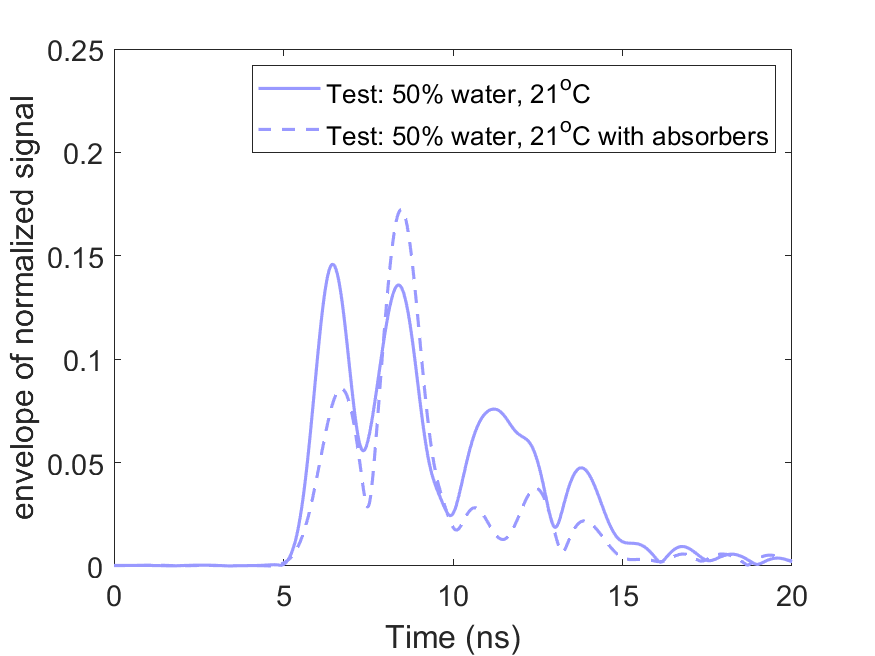}
\caption{Envelope of the time-domain signals for the 50\% mixture measured at 21 $^\text{o}$C without (solid) and with (dashed) absorbing foam sheets surrounding the beaker in the measurement setup. Signals are normalized as in Fig. \ref{fig_sampleS21}.}
\label{fig_absTD}
\end{figure}

The estimation algorithm determines $\Delta t$ and $A$ from the peak amplitude of the envelope of the time-domain signal. This implicitly assumes that the signal propagating through the test medium has the highest amplitude relative to any other path. However, for the 50\% mixture, the higher conductivity attenuates the signal propagating through the test medium (the desired signal) such that its amplitude falls below that of the signal propagating in air around the beaker (the undesired signal). Additionally, the lower permittivity reduces the temporal separation between the desired and undesired signals, and the increased dispersion causes pulse distortion. These two factors result in partial temporal overlap of the desired and undesired signals, making them difficult to distinguish in time. The envelope of the measured time-domain signal for the 50\% water mixture is shown as the solid curve in  Fig. \ref{fig_absTD}. The first peak at around 6 ns corresponds to the signal propagating in air around the beaker (the undesired signal) and the second peak at around 8 ns corresponds to propagation through the test medium (the desired signal). Because the amplitude of the second peak is smaller than that of the first, determining $\Delta t$ and $A$ using the global maximum inaccurately identifies the signal around the beaker as the signal propagating through the test medium. This leads to the large estimation errors shown in Figs. \ref{fig_aircalresults} and \ref{fig_watercalresults} for the 50\% water mixture.

To mitigate interference from the around-the-beaker air path, we performed supplemental measurements using the modified setup described in Section III-E, in which planar absorbers surround the beaker to suppress wave propagating outside the test medium. The envelope of the measured time-domain signal for the 50\% water mixture is shown as the dashed curve in Fig. \ref{fig_absTD}. The absorbers successfully attenuate the signal around the beaker at 6 ns, ensuring that the global maximum of the envelope corresponds to the signal propagating through the test medium. Consequently, $\Delta t$ and $A$ are correctly identified, and the dielectric properties for this lossier mixture can be accurately estimated. The resulting estimates are shown as the hollow orange circles in Figs. \ref{fig_aircalresults} and \ref{fig_watercalresults} for the 50\% water mixture. For the water calibration case, the error in the estimated relative permittivity is significantly reduced from 36.67\% to 13.06\%, and error in imaginary part of complex permittivity is reduced from 4.51\% to 0.56\% when using the modified setup. Supplemental measurements using the modified setup were also performed for the other mixture percentages in the temperature-constant testbed suite; however, these results are not shown here because there is negligible change in estimation accuracy for the less conductive testbeds.

\section{Conclusion}
We have presented and experimentally validated a transmission measurement based technique for estimating both the bulk relative permittivity and effective conductivity of a medium. The technique derives the dielectric properties of the medium under test from the pulse delay and amplitude ratio between transmission measurements through a calibration medium and through the medium under test. We validated the technique using homogeneous binary mixtures of water and methanol in glass beakers. Two testbed suites were implemented to cover a wide range of dielectric properties: temperature-constant suite (room temperature, with volumetric percentage of water from 100\% to 50\%) and temperature-variable suite (100\% water, with temperature from 25 $^\text{o}$C to 60 $^\text{o}$C). When an air calibration method was used, the estimation errors in the relative permittivity were within 10\% of the magnitude of the complex permittivity across all testbeds. When a water calibration method was used, the mean estimation error in the relative permittivity was less than 5\% and the mean estimation error in the imaginary part of the complex permittivity was less than 1\% of the magnitude of the complex permittivity. The water calibration method is more accurate in our experimental setup because it captures the change in antenna directivity and reflections at the air–glass and glass–medium interfaces.

To the authors' knowledge, this is the first time accurate estimation of effective conductivity has been achieved using a non-contact transmission measurement based technique. The ability of the proposed method to accurately estimate both the bulk relative permittivity and effective conductivity from fast transmission measurements holds promise for applications that require near-real-time assessment and monitoring of the bulk dielectric properties of a medium, such as mixture composition and temperature monitoring, diagnostic radar imaging, and array-beamforming-based hyperthermia treatment.

\section{Acknowledgment}
The authors would like to thank Ahona Bhattacharyya and Professor Jeffrey A. Nanzer at Michigan State University for technical discussions and collaboration on an experimental pilot study that served as a precursor to the technique and investigation presented here. The authors also thank Liam Connelly and Professor Mark Allie at the University of Wisconsin-Madison for their assistance with antenna fabrication and guidance using a solder reflow oven, respectively.

\bibliographystyle{IEEEtran}
\bibliography{lib}

@article{haldes_temperature-_2025,
	title = {Temperature- and Volume-Fraction-Dependent Debye Model for the Dielectric Properties of Binary Mixtures of Water and Methanol at Microwave Frequencies},
	issn = {1557-9670},
	doi = {10.1109/TMTT.2025.3570601},
	urldate = {2025-08-06},
	journal = {IEEE Trans. Microw. Theory Techn.},
	author = {Haldes, Tessa A. and Sun, Hai-Han and Hagness, Susan C.},
	year = {2025},
	pages = {1--9},
}

@article{mojabi_microwave_2025,
	title = {Microwave Imaging for Breast Cancer Detection: {Performance} Assessment of a Next-Generation Transmission System},
	volume = {72},
	issn = {1558-2531},
	shorttitle = {Microwave {Imaging} for {Breast} {Cancer} {Detection}},
	doi = {10.1109/TBME.2024.3521410},
	number = {6},
	urldate = {2025-08-07},
	journal = {IEEE Trans. Biomed. Eng.},
	author = {Mojabi, Pedram and Bourqui, Jeremie and Lasemiimeni, Zahra and Grewal, Baldeep and Fear, Elise},
	month = jun,
	year = {2025},
	pages = {1787--1799},
}

@article{li_numerical_2003,
	title = {Numerical and Experimental Investigation of an Ultrawideband Ridged Pyramidal Horn Antenna With Curved Launching Plane for Pulse Radiation},
	volume = {2},
	doi = {10.1109/LAWP.2003.820708},
	journal = {IEEE Antennas Wireless Propag. Lett.},
	author = {Li, Xu and Hagness, Susan and Choi, Min and van der Weide, Daniel},
	month = feb,
	year = {2003},
	pages = {259--262},
}

@article{mojabi_assessment_2025,
	title = {Assessment of Breast Composition with A Transmission-based Microwave Imaging System},
	issn = {1558-2531},
	doi = {10.1109/TBME.2025.3584669},
	urldate = {2025-08-18},
	journal = {IEEE Trans. Biomed. Eng.},
	author = {Mojabi, Pedram and Bourqui, Jeremie and Docktor, Bobbie-Jo and Tsang, Roger Y. and Fear, Elise},
	year = {2025},
	pages = {1--11},
}

@article{mazumder_free-space_2023,
	title = {Free-Space Time-Domain Approach for Dielectric Imaging of Biological Tissues},
	volume = {7},
	issn = {2475-1472},
	doi = {10.1109/LSENS.2023.3336898},
	number = {12},
	urldate = {2025-08-19},
	journal = {IEEE Sens. Lett.},
	author = {Mazumder, Annesha and Khasnobish, Anwesha and Chakravarty, Tapas and Akhtar, Mohammad Jaleel},
	month = dec,
	year = {2023},
	pages = {1--4},
}

@article{mojabi_fast_2025,
	title = {Fast {3D} Breast Imaging With a Transmission-Based Microwave System},
	volume = {44},
	issn = {1558-254X},
	doi = {10.1109/TMI.2025.3527916},
	number = {5},
	urldate = {2025-08-20},
	journal = {IEEE Trans. Med. Imag.},
	author = {Mojabi, Pedram and Bourqui, Jeremie and Fear, Elise},
	month = may,
	year = {2025},
	pages = {2206--2217},
}

@article{bourqui_system_2016,
	title = {System for Bulk Dielectric Permittivity Estimation of Breast Tissues at Microwave Frequencies},
	volume = {64},
	copyright = {https://ieeexplore.ieee.org/Xplorehelp/downloads/license-information/IEEE.html},
	issn = {0018-9480, 1557-9670},
	doi = {10.1109/TMTT.2016.2586486},
	language = {en},
	number = {9},
	urldate = {2024-05-24},
	journal = {IEEE Trans. Microw. Theory Techn.},
	author = {Bourqui, Jeremie and Fear, Elise C.},
	month = sep,
	year = {2016},
	pages = {3001--3009},
}

@inproceedings{haldes_estimating_2024,
	title = {Estimating the Spatial Average of Breast Tissue Permittivity Using Single- and Multiple-Channel Transmission Measurements for Patient-Specific Microwave Hyperthermia Beamformer Design},
	doi = {10.23919/USNC-URSINRSM60317.2024.10465186},
	urldate = {2025-08-20},
	booktitle = {Proc. United States Nat. Committee URSI Nat. Radio Sci. Meeting (USNC-URSI NRSM)},
	author = {Haldes, Tessa A. and Hagness, Susan C.},
	month = jan,
	year = {2024},
	pages = {3--4},
}

@article{luo_measurement_2025,
	title = {A Measurement Technique Along With Data-Processing Approach Related to Time-Varying Complex Permittivity and Thickness of Materials},
	volume = {73},
	issn = {1557-9670},
	doi = {10.1109/TMTT.2025.3562764},
	number = {8},
	urldate = {2025-08-20},
	journal = {IEEE Trans. Microw. Theory Techn.},
	author = {Luo, Hang and He, Ziyuan and Chen, Bo and Tian, Jing and Ma, Ping},
	month = aug,
	year = {2025},
	pages = {5038--5060},
}

@article{norouzzadeh_numerical_2020,
	title = {Numerical and experimental analysis of a transmission-based breast imaging system: a study of application to patients},
	volume = {12},
	issn = {1759-0787, 1759-0795},
	shorttitle = {Numerical and experimental analysis of a transmission-based breast imaging system},
	doi = {10.1017/S1759078720000240},
	language = {en},
	number = {6},
	urldate = {2025-08-20},
	journal = {Int. J. Microw. Wireless Technol.},
	author = {Norouzzadeh, Elham and Chamaani, Somayyeh and Moll, Jochen and Kexel, Christian and Nguyen, Duy Hai and Hübner, Frank and Bazrafshan, Babak and Vogl, Thomas J. and Krozer, Viktor},
	month = jul,
	year = {2020},
	pages = {469--476},
}

@manual{keysightWeb,
    title = {N1501A Dielectric Probe Kit 10 MHz to 50 GHz},
    organization = {Technical Overview, Keysight Technol.},
    address = {Santa Rosa, CA, USA},
    url = {https://www.keysight.com/us/en/assets/7018-04631/technical-overviews/5992-0264.pdf},
    month = {May},
    year = {2020},
}

@inproceedings{wang_dielectric_2024,
	title = {A Dielectric Constant Estimation System Based on Transmission Coefficients},
	doi = {10.1109/EEPS63402.2024.10804359},
	urldate = {2025-09-08},
	booktitle = {Proc. 3rd Int. Conf. Energy Eng. Power Syst. (EEPS)},
	author = {Wang, Zhigang and Zhang, Jingjing and Zhang, Yan and Cao, Rui and Tao, Xiaohui and Qi, Xianjun},
	month = aug,
	year = {2024},
	pages = {1031--1035},
}

@article{ellison_permittivity_2007,
	title = {Permittivity of Pure Water, at Standard Atmospheric Pressure, over the Frequency Range 0–{25THz} and the Temperature Range 0–100°{C}},
	volume = {36},
	issn = {0047-2689},
	doi = {10.1063/1.2360986},
        number = {1},
	urldate = {2024-01-22},
	journal = {J. Phys. Chem. Ref. Data},
	author = {Ellison, W. J.},
	month = mar,
	year = {2007},
	pages = {1--18},
}

@article{chan_material_2015,
	title = {Material Characterization of Arbitrarily Shaped Dielectrics Based on Reflected Pulse Characteristics},
	volume = {63},
	issn = {1557-9670},
	doi = {10.1109/TMTT.2015.2418199},
	number = {5},
	urldate = {2025-09-10},
	journal = {IEEE Trans. Microw. Theory Techn.},
	author = {Chan, Kevin Khee-Meng and Tan, Adrian Eng-Choon and Li, Lin and Rambabu, Karumudi},
	month = may,
	year = {2015},
	pages = {1700--1709},
}

@article{janani_hepatic_2021,
	title = {Hepatic Steatosis Detection Using Differential Effective Permittivity},
	volume = {69},
	issn = {1558-2221},
	doi = {10.1109/TAP.2021.3090508},
	number = {12},
	urldate = {2025-09-10},
	journal = {IEEE Trans. Antennas Propag.},
	author = {Janani, Azin S. and Rezaeieh, Sasan Ahdi and Darvazehban, Amin and Zamani, Ali and Brankovic, Aida and Mohammed, Beadaa and Macdonald, Graeme A. and Abbosh, Amin M.},
	month = dec,
	year = {2021},
	pages = {8842--8853},
}

@article{zamani_estimation_2017,
	title = {Estimation of Frequency Dispersive Complex Permittivity Seen by Each Antenna for Enhanced Multistatic Radar Medical Imaging},
	volume = {65},
	issn = {1558-2221},
	doi = {10.1109/TAP.2017.2702703},
	number = {7},
	urldate = {2025-09-10},
	journal = {IEEE Trans. Antennas Propag.},
	author = {Zamani, Ali and Abbosh, Amin M.},
	month = jul,
	year = {2017},
	pages = {3702--3711},
}

@article{zhang_single-frequency_2021,
	title = {Single-Frequency Imaging and Material Characterization Using Reconfigurable Reflectarrays},
	volume = {69},
	issn = {1557-9670},
	doi = {10.1109/TMTT.2021.3061597},
	number = {7},
	urldate = {2025-09-08},
	journal = {IEEE Trans. Microw. Theory Techn.},
	author = {Zhang, Weite and Gomez-Sousa, Hipolito and Heredia-Juesas, Juan and Martinez-Lorenzo, Jose A.},
	month = jul,
	year = {2021},
	pages = {3360--3371},
}

@manual{planarAbs,
    title = {Technical Data Sheet: C-RAM C-645 700 MHz-3 GHz ISOLATION FOAM},
    organization = {Cuming Microwave},
    address = {Avon, MA, USA},
    url = {https://www.ramayes.com/Data%20Files/Cuming%20Microwave/320-9A%20C-RAM%20PIM%20645.pdf},
    month = {November},
    year = {2013},
}

@incollection{balanis_ch4,
publisher = {John Wiley \& Sons, Ltd},
isbn = {9781394180042},
title = {Wave Propagation and Polarization},
booktitle = {Advanced Engineering Electromagnetics},
author = {Balanis, Constantine A.},
address      = {Hoboken, NJ, USA},
chapter = {4},
section = {3.1},
pages = {127-177},
doi = {https://doi.org/10.1002/9781394180042.ch4},
year = {2023},
}

@article{zastrow20103d,
	title={3{D} computational study of non-invasive patient-specific microwave hyperthermia treatment of breast cancer},
	author={Zastrow, Earl and Hagness, Susan C and Van Veen, Barry D},
	journal= {Phys. Med. Biol.},
	volume={55},
	number={13},
	pages={3611},
	year={2010},
	publisher={IOP Publishing}
}

@booklet{buckley_circular_1958,
	title = {Tables of dielectric dispersion data for pure liquids and dilute solutions},
	language = {en},
	urldate = {2024-05-16},
	organization = {U.S. Dept. Commerce, Nat. Bureau
Standards, Washington, DC, USA, Tech. Rep. 589},
	author = {Buckley, Floyd and Maryott, Arthur A.},
	month = Nov,
	year = {1958},
}

@article{kaatze_complex_1989,
	title = {The Complex Dielectric Spectrum of Aqueous Methanol and Isopropanol Solutions},
	volume = {165},
	copyright = {De Gruyter expressly reserves the right to use all content for commercial text and data mining within the meaning of Section 44b of the German Copyright Act.},
	issn = {2196-7156},
	doi = {10.1524/zpch.1989.165.Part_1.103},
	language = {en},
	number = {1},
	urldate = {2024-01-22},
	journal = {Z. Phys. Chem. Neue Folge},
	author = {Kaatze, U. and Schäfer, M. and Pottel, R.},
	month = jan,
	year = {1989},
	Publisher= {De Gruyter},
	pages = {103--117},
}

@inproceedings{mojabi_aps_ursi,
	title = {Estimating Breast Composition With Microwave Permittivity and Attenuation},
	author = {Mojabi, Pedram and Bourqui, Jeremie and Tsang, Roger Y. and Fear, Elise},
	month = jul,
	year = {2025},
    booktitle = {Proc. IEEE Int. Symp. Antennas Propag. USNC-URSI Radio Sci. Meeting (AP-S/URSI)},
}

@ARTICLE{bond_2003,
  author={Bond, E.J. and Xu Li and Hagness, S.C. and Van Veen, B.D.},
  journal= {IEEE Trans. Antennas Propag.}, 
  title={Microwave imaging via space-time beamforming for early detection of breast cancer}, 
  year={2003},
  volume={51},
  number={8},
  pages={1690-1705},
  doi={10.1109/TAP.2003.815446}}

\end{document}